\RequirePackage[T1]{fontenc}
\documentclass[12pt,journal,onecolumn]{IEEEtran}
\usepackage[letterpaper,margin=1in]{geometry}
\usepackage{amsmath,amssymb}
\usepackage{array,booktabs}
\usepackage{cite}
\usepackage[hidelinks]{hyperref}
\allowdisplaybreaks[1]
\newtheorem{theorem}{Theorem}
\newtheorem{lemma}{Lemma}
\newtheorem{definition}{Definition}
\newtheorem{corollary}{Corollary}
\newtheorem{example}{Example}
\newtheorem{problem}{Problem}
\DeclareMathOperator{\cof}{cof}
\DeclareMathOperator{\tr}{tr}
\DeclareMathOperator{\ord}{ord}
\hypersetup{pdftitle={Extremal Connection Integers of Binary Ring FCSRs}}
\begin{document}

\title{Extremal Connection Integers\\of Binary Ring FCSRs}
\author{Zhiqiang Lin, Chunming Tang and Zhihong Deng%
\thanks{Zhiqiang Lin and Chunming Tang are with PEI DINGYI Institute of Cryptology and School of Mathematics and Information Science, Guangzhou University, Guangzhou, 510006 China.}%
\thanks{Zhihong Deng is with the School of Computer, University of South China, Hengyang 421001, China.}%
\thanks{Correspondence: Chunming Tang (ctang@gzhu.edu.cn)}}
\maketitle

\begin{abstract}
A feedback with carry shift register (FCSR) is a sequence generator
whose feedback function uses integer addition with carry. FCSRs have
been used in the design of stream ciphers and lightweight hash
functions. We consider binary ring FCSRs with fan-out at most two
and critical path length at most one. These bounds are optimal for
hardware implementation when at least one additional feedback is
present. The properties of the generated sequences,
including their periods, depend on the connection integer. In this
paper, we determine the minimum and maximum magnitudes of the
connection integer under these hardware constraints. Let $n$ denote
the number of main register cells. The minimum is $1$ for $n\geq5$.
The maximum is $5$ for $n=2$ and $1263$ for $n=7$. For the remaining
lengths $n=3k$, $3k+1$, and $3k+2$ with $k\geq1$, the respective
maxima are $24^k-(-3)^k$, $2\cdot24^k-(-3)^k$, and
$152\cdot24^{k-1}+31(-3)^{k-1}$. As $n$ grows, the minimum bit
length remains $1$, while the maximum is approximately $1.5283n$.
The equality conditions in Hadamard's inequality lead to three
constructions of binary ring FCSRs. We prove their optimality for
$n\geq8$ by exploiting the block structure of the associated
matrices to derive a sharp determinant bound.
\end{abstract}
\begin{IEEEkeywords}
Feedback with carry shift registers (FCSRs), ring FCSRs, connection
integers, hardware implementation, determinant bounds.
\end{IEEEkeywords}

\section{Introduction}\label{sec:intro}

\IEEEPARstart{K}{lapper} and Goresky introduced feedback with carry
shift registers (FCSRs) to generate sequences by using integer addition
with carry~\cite{KG97}. In a binary linear feedback shift register
(LFSR), the sum of the feedback bits is computed modulo two. In a
binary FCSR, the least significant bit of the sum is stored in a main
cell and the carry is used at the next clock. The output sequences of
FCSRs admit a description in the ring of $2$-adic integers. The
connection integer plays a role similar to that of the connection
polynomial of an LFSR.

The same sequence may be generated by registers with different
feedback connections. The choice of these connections affects the
critical path and the fan-out of a hardware implementation. The two
classical representations of FCSRs are the Fibonacci and Galois
representations~\cite{GK02}. Arnault \emph{et al.} introduced the ring
representation~\cite{Arn09}, in which both the sources and the
destinations of the feedbacks can be distributed among the cells.
Arnault, Berger, and Pousse~\cite{Arn11} expressed both the connection
integer and the hardware parameters of an FCSR in terms of its
transition matrix.

FCSRs have been used in the design of several stream ciphers.
In the F-FCSR family, a linear filter combines selected bits of the
main register~\cite{FFCSR}. The software-oriented stream cipher
X-FCSR uses two 256-bit FCSRs~\cite{XFCSR}. In RFF8, Gundaram
\emph{et al.}~\cite{RFF8} used a binary ring FCSR to generate
eight output bits per clock cycle. Other applications include the
GLUON family of lightweight hash functions~\cite{GLUON}, satellite
image encryption with three Galois FCSRs~\cite{Satellite}, and
pseudorandom number generation with quartic vectorial
FCSRs~\cite{Quartic}.

\subsection{Binary FCSRs and Their Connection Integers}

\begingroup
\setlength{\abovedisplayskip}{6pt plus 2pt minus 3pt}
\setlength{\belowdisplayskip}{6pt plus 2pt minus 3pt}
Let $n\geq 2$ be the number of cells in the main register, excluding
the carry cells. Write $m(t)$ and $c(t)$ for the column
vectors of the main bits and the carries at time $t$, respectively.
A binary FCSR with transition matrix $A=(a_{ij})\in\{0,1\}^{n\times n}$
is updated according to
\begin{equation}\label{eq:update}
 A m(t)+c(t)=m(t+1)+2c(t+1),
\end{equation}
where $m_i(t+1)\in\{0,1\}$ and $c_i(t+1)$ is a nonnegative integer.
Thus $a_{ij}=1$ means that the output of cell $j$ is used to update
cell $i$. All matrices are indexed starting at one. Matrix products,
sums and determinants are taken over the integers or the reals unless
otherwise specified.

Multiplying \eqref{eq:update} by $2^{t+1}$ and summing in the
$2$-adic integers gives~\cite{Arn11}
\begin{equation}\label{eq:series}
 (I_n-2A)\sum_{t\geq0}m(t)2^t=m(0)+2c(0),
\end{equation}
where $I_n$ denotes the identity matrix of order $n$. Since $I_n-2A$
is the identity modulo two, its determinant is odd. Multiplication
by its adjugate shows that the series in each cell has a rational
representation with common denominator $\det(I_n-2A)$. This determinant
is called the \emph{connection integer}. Throughout this paper we write
\begin{equation}\label{eq:q}
 q(A)=\big|\det(I_n-2A)\big|
\end{equation}
for its magnitude, or simply $q$ when $A$ is understood.

For example, suppose that the series in a cell is $-u/d$, where
$0<u<d$ and $\gcd(u,d)=1$. Then $d$ divides $q$ and the sequence is
purely periodic with least period~\cite{KG97,Arn11}
\[
 \ord_d(2)=\min\{s\geq1: 2^s\equiv1\pmod d\}.
\]
If $d=q$ is prime and $2$ is a primitive root modulo $q$, the period is
$q-1$. In general the reduced denominator depends also on the initial
state. Consequently, a bound on $q$ limits the possible periods, but
maximizing $q$ need not maximize the period. Recent studies have
also investigated the imbalance of FCSR sequences~\cite{Lou24}
and the dependence of their arithmetic autocorrelation on the
connection integer~\cite{Ede25,Xiao26}.

Let $P=(p_{ij})$ be the cyclic shift matrix of order $n$. Its only
nonzero entries are
\begin{equation}\label{eq:P}
 p_{i,i+1}=1\quad(1\leq i<n),\qquad p_{n1}=1.
\end{equation}
We use the convention that the connection from cell $1$ to cell $n$
is included in the shift. For $d_1,\ldots,d_{n-1}\in\{0,1\}$, the two
classical matrices have the forms
\begin{equation}\label{eq:classical}
 A_{\rm F}=\begin{pmatrix}
 0&1&0&\cdots&0\\
 0&0&1&\cdots&0\\
 \vdots&\vdots&\vdots&\ddots&\vdots\\
 0&0&0&\cdots&1\\
 1&d_{n-1}&d_{n-2}&\cdots&d_1
 \end{pmatrix},\qquad
 A_{\rm G}=\begin{pmatrix}
 d_1&1&0&\cdots&0\\
 d_2&0&1&\cdots&0\\
 \vdots&\vdots&\vdots&\ddots&\vdots\\
 d_{n-1}&0&0&\cdots&1\\
 1&0&0&\cdots&0
 \end{pmatrix}.
\end{equation}
The additional feedbacks are confined to the last row in $A_{\rm F}$
and to the first column in $A_{\rm G}$. In particular, $d_1$ specifies
the only possible self-feedback in either representation. Expansion
along this row or column gives
\[
 q(A_{\rm F})=q(A_{\rm G})=2^n-1+\sum_{i=1}^{n-1}2^i d_i .
\]
\endgroup
It follows that the exact range of magnitudes in either classical
representation consists of the odd integers satisfying
\begin{equation}\label{eq:classical-range}
 2^n-1\leq q\leq 2^{n+1}-3.
\end{equation}

In the ring representation a transition matrix has the form $A=P+F$.
The ones in $F=(f_{ij})$ specify the additional feedbacks. They may
occupy any positions left vacant by $P$, subject to the hardware
requirements described below.

\subsection{Hardware Criteria and the Extremal Problem}

The main register can be implemented by a cascade of flip-flops.
We consider the two hardware criteria used for ring LFSRs
in~\cite{Revisit} and for FCSRs in~\cite{Arn09,Arn11}. For FCSRs
we count the critical path in adders with carry. Let $w_{\rm r}$ and
$w_{\rm c}$ denote the largest row and column weights of $A$,
respectively.

\emph{Critical path length.} The critical path length is the maximum
number of gates through which a signal must pass. A shorter critical
path allows the circuit to operate at a higher clock frequency.
The inputs to cell $i$ are specified by
row $i$. With a parallel arrangement of the adders, the maximum number
of adders in a signal path is $\lceil\log_2 w_{\rm r}\rceil$.

\emph{Fan-out.} The fan-out is the maximum number of gates driven
by a single flip-flop. A large fan-out increases peak power
consumption and may facilitate differential power
analysis~\cite{Arn11}. Column $j$ specifies the cells that use the output of
cell $j$. The maximum number of such uses is $w_{\rm c}$.

Each row and each column of $P$ already contains one 1. A single
additional feedback raises both maximum weights to at least two.
Thus among ring FCSRs with at least one additional feedback, a
critical path of length one and a fan-out of two are simultaneously
optimal for these criteria. They are attained when no two additional
feedbacks share a row or a column.

We denote by $\mathcal A_n$ the set of matrices $A=P+F$ such that
\begin{equation}\label{eq:admissible}
\begin{gathered}
 f_{ij}\in\{0,1\},\qquad p_{ij}f_{ij}=0,\\
 \sum_{j=1}^n f_{ij}\leq1,\qquad \sum_{i=1}^n f_{ij}\leq1 .
\end{gathered}
\end{equation}
The two inequalities hold for every row and every column. The number
of additional feedbacks can be any integer from zero to $n$. In particular $P$
itself belongs to $\mathcal A_n$.

\begin{example}\label{ex:five}
Consider the following two matrices in $\mathcal A_5$.
\[
 A_1=\begin{pmatrix}
 0&1&0&0&0\\
 1&0&1&0&0\\
 0&1&0&1&0\\
 0&0&0&1&1\\
 1&0&1&0&0
 \end{pmatrix},\quad
 A_2=\begin{pmatrix}
 0&1&1&0&0\\
 0&0&1&1&0\\
 0&0&0&1&1\\
 1&0&0&0&1\\
 1&1&0&0&0
 \end{pmatrix}.
\]
Both have critical path length one and fan-out two. Direct calculation
gives $q(A_1)=1$ and $q(A_2)=183$. For the same number of main cells,
\eqref{eq:classical-range} gives $31\leq q\leq61$.
\end{example}

The two values in Example~\ref{ex:five} lie on opposite sides of
the classical interval. This leads to the following question.

\begin{problem}\label{prob:extrema}
Determine the minimum and maximum magnitudes of the connection
integer over $\mathcal A_n$, namely,
\begin{equation}\label{eq:extrema}
 L_n=\min_{A\in\mathcal A_n}q(A),\qquad
 T_n=\max_{A\in\mathcal A_n}q(A).
\end{equation}
\end{problem}

\subsection{Previous Results and Our Contributions}

Arnault \emph{et al.}~\cite{Arn09} fixed the
register length
and used the size of the connection integer as a criterion for selecting
transition matrices. Pousse~\cite{Pousse} observed that ring FCSRs can achieve
longer periods than classical FCSRs with the same number of main
register cells and raised the question of how far this improvement
can go.

Another line of work starts with a prescribed connection integer.
Arnault \emph{et al.}~\cite{Arn11} introduced
the minimum storage size for a given connection integer, including
the storage of carries, and conjectured the existence of realizations
with critical path length one and fan-out two. Constructions for
ternary and binary matrices were studied in~\cite{Pei15,Lin17,Lin18}.
In Problem~\ref{prob:extrema}, the number of main cells is fixed and
the connection integer varies.
To the best of our knowledge, the two extrema under
\eqref{eq:admissible} have not been determined previously.

The maximum determinant problem for binary matrices has been studied
under constraints on the row and column sums~\cite{Fallat} and on
the number of ones~\cite{Araujo}. In \eqref{eq:extrema}, we maximize
$\left|\det(I_n-2A)\right|$ over binary matrices of the form $A=P+F$
satisfying \eqref{eq:admissible}.

Our main results are as follows.
\begin{theorem}\label{thm:min}
The minimum is $L_2=L_4=3$, $L_3=5$, and $L_n=1$ for all $n\geq5$.
\end{theorem}
\begin{theorem}\label{thm:max}
The maximum is $T_2=5$ and $T_7=1263$. For $n\geq3$ and $n\neq7$,
\begin{equation}\label{eq:sharp}
 T_n=
 \begin{cases}
 24^k-(-3)^k,&n=3k,\\
 2\cdot24^k-(-3)^k,&n=3k+1,\\
 152\cdot24^{k-1}+31(-3)^{k-1},&n=3k+2 .
 \end{cases}
\end{equation}
\end{theorem}

\noindent For $n\geq5$, the minimum bit length of $q$ is $1$.
By \eqref{eq:sharp}, the maximum bit length is
$\lfloor\log_2 T_n\rfloor+1=(\log_2 24)n/3+O(1)$,
which is approximately $1.5283n$ bits for large $n$.

Section~\ref{sec:min} proves Theorem~\ref{thm:min} and deals with the
small orders. Section~\ref{sec:reform} transforms the maximum problem
into a determinant problem for a partial permutation matrix and
a cyclic permutation matrix.
The equality conditions of a general bound in Section~\ref{sec:equal}
lead to the constructions in Section~\ref{sec:construct}.
Section~\ref{sec:upper} proves their optimality for $n\geq8$ by a
single argument for the three residue classes. Section~\ref{sec:end}
concludes the paper. The determinant estimates used in the proof
are given in Appendices~\ref{app:a}--\ref{app:c}.

\section{The Minimum Magnitude of Connection Integers}\label{sec:min}

In this section, we prove Theorem~\ref{thm:min}. Since
$I_n-2A\equiv I_n\pmod 2$, the connection integer is odd. Hence
\[
 L_n\geq 1.
\]
To prove equality for every $n\geq5$, it suffices to construct
a matrix $A\in\mathcal A_n$ such that $\det(I_n-2A)=-1$.

\begin{IEEEproof}[Proof of Theorem~\ref{thm:min}]
Let $n\geq5$ and write $n=2m+\varepsilon$ with
$\varepsilon\in\{0,1\}$. Set
\begin{equation}\label{eq:minimal}
\begin{aligned}
 f_{m,1}=f_{n-1,n-1}=f_{n,m+1}&=1,\\
 f_{n-2,m}&=\varepsilon
\end{aligned}
\end{equation}
and set all other entries of $F$ to zero. The ones are in distinct
rows and columns and avoid the ones in $P$. Thus $A=P+F$ belongs to
$\mathcal A_n$.

Rows $m$ and $n$ of $A$ both have their ones in columns $1$ and
$m+1$. Thus the corresponding equations of $(I_n-2A)x=0$ are
\[
 x_m=2(x_1+x_{m+1}),\qquad x_n=2(x_1+x_{m+1}).
\]
We eliminate all variables except $u=x_m$ and $v=x_n$ to reduce
the determinant to one of order two.

Put $B=I_n-2A$. Move rows $m$ and $n$ of $B$ to the end and apply
the same permutation to the columns, preserving the order of the
remaining indices.
The leading submatrix of order $n-2$ is upper triangular. Its only
diagonal entry different from one is $-1$ in the original row $n-1$,
owing to the self-feedback. Its determinant is therefore $-1$.

We use the original indices to eliminate the other variables.
Rows $n-1$ and $n-2$ give
\[
 x_{n-1}=-2v,\qquad x_{n-2}=2x_{n-1}+2\varepsilon u.
\]
For $1\leq i\leq n-3$, $i\neq m$, we have $x_i=2x_{i+1}$. Hence
\[
 x_1=2^{m-1}u,\quad
 x_{m+1}=2^{m-1}\big(\varepsilon u-(1+\varepsilon)v\big).
\]
Since $1+\varepsilon=2^\varepsilon$, we obtain
\[
 2(x_1+x_{m+1})=a(u-v),\qquad a=2^{m+\varepsilon}.
\]
The two remaining equations are $u=a(u-v)$ and $v=a(u-v)$.
Multiplying the determinant of their coefficient matrix by that
of the leading submatrix gives
\[
 \det B=-\det\begin{pmatrix}1-a&a\\-a&1+a\end{pmatrix}=-1.
\]
Thus $L_n=1$ for all $n\geq5$.

Table~\ref{tab:small} lists the extrema for $2\leq n\leq7$ obtained
by exhaustive search with exact determinant evaluations~\cite{Bareiss}.
Thus $L_2=L_4=3$ and $L_3=5$, completing the proof of
Theorem~\ref{thm:min}.
\end{IEEEproof}

\begin{table}[!htbp]
\caption{Extrema for small orders}\label{tab:small}
\centering
\small
\renewcommand{\arraystretch}{1.14}
\begin{tabular*}{0.76\linewidth}{@{\extracolsep{\fill}}lrrrrrr@{}}
\toprule
$n$&2&3&4&5&6&7\\
\midrule
$|\mathcal A_n|$&4&18&108&780&6600&63840\\
$L_n$&3&5&3&1&1&1\\
$T_n$&5&27&51&183&567&1263\\
\bottomrule
\end{tabular*}
\end{table}

Table~\ref{tab:small} also proves Theorem~\ref{thm:max} for $2\leq n<8$.
It remains to determine $T_n$ for $n\geq8$.

\section{Reformulation of the Maximum Problem and Determinant Preliminaries}\label{sec:reform}

\subsection{An Equivalent Representation}

For $A=P+F\in\mathcal A_n$, let
\[
 R=P^{-1}=P^\top,\qquad S=RF.
\]
In $R$ the ones are in positions $(1,n)$ and $(i,i-1)$ for
$2\leq i\leq n$. Thus $s_{1j}=f_{nj}$ and $s_{ij}=f_{i-1,j}$ for
$i>1$. Since $RP=I_n$, we have $RA=I_n+S$ and
\[
 -R(I_n-2A)=2RP+2RF-R=2I_n+2S-R.
\]
Since $\det(-R)=(-1)^n(-1)^{n-1}=-1$, it follows that
\begin{equation}\label{eq:transform}
 q=\left|\det(2I_n+2S-R)\right|.
\end{equation}
A binary matrix with at most one 1 in each row and each column is
called a \emph{partial permutation matrix}. Left multiplication by
$R$ permutes the rows of $F$, so $S$ is a partial permutation matrix.
Moreover, $s_{ii}=\sum_j p_{ji}f_{ji}=0$. Conversely, for every such
$S$ with zero diagonal, $F=PS$ satisfies \eqref{eq:admissible}, since
$p_{ij}=1$ implies $f_{ij}=s_{jj}=0$. The zero diagonal restriction
is on $S$. A diagonal entry of $F$ may still be one.

In \eqref{eq:transform}, we can put $I_n+S$ in block diagonal form
and apply Fischer's inequality~\cite{Horn} to the Gram matrix of
$2I_n+2S-R$ using the same partition.

\begin{example}\label{ex:four}
For $n=4$, write $A=P+F$ as follows.
\[
 \begin{pmatrix}
 0&1&0&0\\0&0&1&1\\1&0&0&1\\1&0&1&0
 \end{pmatrix}
 =
 \begin{pmatrix}
 0&1&0&0\\0&0&1&0\\0&0&0&1\\1&0&0&0
 \end{pmatrix}
 +
 \begin{pmatrix}
 0&0&0&0\\0&0&0&1\\1&0&0&0\\0&0&1&0
 \end{pmatrix}.
\]
Left multiplication by $R$ moves the last row to the top and shifts
the other rows down by one. Thus $P$ becomes $I_4$ and $F$ becomes
$S$, where
\[
 R=P^{-1}=\begin{pmatrix}
 0&0&0&1\\1&0&0&0\\0&1&0&0\\0&0&1&0
 \end{pmatrix},\quad
 S=RF=\begin{pmatrix}
 0&0&1&0\\0&0&0&0\\0&0&0&1\\1&0&0&0
 \end{pmatrix}.
\]
Thus $-R$ maps $I_4-2A$ to $2I_4+2S-R$.
\[
 \begin{pmatrix}
 1&-2&0&0\\0&1&-2&-2\\-2&0&1&-2\\-2&0&-2&1
 \end{pmatrix}
 \ \xrightarrow{\ -R\ }\
 \begin{pmatrix}
 2&0&2&-1\\-1&2&0&0\\0&-1&2&2\\2&0&-1&2
 \end{pmatrix}.
\]
The two determinants are $-51$ and $51$, respectively, so $q=51$.
\end{example}

\subsection{Decomposition Into Paths and Cycles}

For a partial permutation matrix $X=(x_{ij})$, write $i\to j$ if
$x_{ij}=1$. This arrow records a matrix position from row to column.
The physical signal in \eqref{eq:update} travels from cell $j$ to
cell $i$. A directed path on $m$ distinct indices has arrows
$i_1\to i_2\to\cdots\to i_m$. Adding $i_m\to i_1$ gives a cycle.
In path order the corresponding block is $J_m$, with ones just
above the main diagonal and zeros elsewhere. In particular $J_1=(0)$.
For $m\geq2$, let $C_m$ be obtained from $J_m$ by setting entry
$(m,1)$ to one. For example,
\[
 J_3=\begin{pmatrix}0&1&0\\0&0&1\\0&0&0\end{pmatrix},
 \qquad
 C_3=\begin{pmatrix}0&1&0\\0&0&1\\1&0&0\end{pmatrix}.
\]
Here $J_3$ represents the path $1\to2\to3$, and $C_3$ represents
the cycle $1\to2\to3\to1$.

Every index of $S$ has at most one predecessor and one successor.
Starting at each index without a predecessor and following its
successors gives disjoint paths, including isolated indices.
The remaining indices belong to disjoint cycles. Put the indices of
each component together in path or cycle order. The same permutation
of rows and columns in $S$ and $R$ gives matrices $S'$ and $R'$.
Then $S'$ is a direct sum of blocks $J_m$ and $C_m$, whereas $R'$
still consists of a single cycle on all $n$ indices. We use $\oplus$
for a direct sum and $C_3^{\oplus k}$ for $k$ copies of $C_3$.

In Example~\ref{ex:four}, the nonzero entries $s_{13}$, $s_{34}$,
and $s_{41}$ give the cycle $1\to3\to4\to1$, and index $2$ is
isolated. The arrows of $R$ form the cycle $1\to4\to3\to2\to1$.
Ordering both the rows and the columns of $S$ and $R$ as
$1,3,4,2$ gives
\[
 S'=\left(\begin{array}{ccc|c}
 0&1&0&0\\0&0&1&0\\1&0&0&0\\\hline
 0&0&0&0\end{array}\right),\quad
 R'=\left(\begin{array}{ccc|c}
 0&0&1&0\\0&0&0&1\\0&1&0&0\\\hline
 1&0&0&0\end{array}\right).
\]
Thus $S'=C_3\oplus J_1$, while $R'$ represents the single cycle
$1\to3\to2\to4\to1$ in the new numbering.

Conversely, let $S'$ be any direct sum of path and cycle blocks and
let $R'$ represent a single $n$-cycle. Choose a permutation matrix
$U$ such that $UR'U^\top=P^{-1}$. Then $F=PUS'U^\top$ gives
$A=P+F\in\mathcal A_n$ with
\[
 \det(I_n-2A)=-\det(2I_n+2S'-R').
\]
Dropping the primes in the block representation, we obtain
\begin{equation}\label{eq:problemRS}
 T_n=\max_{S,R}\left|\det(2I_n+2S-R)\right|,
\end{equation}
where $S$ ranges over these direct sums of order $n$ and $R$ ranges
over all permutation matrices of a single $n$-cycle.

\subsection{Determinant Preliminaries}\label{sec:pre}
We recall the determinant identities and inequalities used below
\cite{Horn}. If $\mathcal I=\{i_1,\ldots,i_m\}$ with
$i_1<\cdots<i_m$, then $X(\mathcal I)$ denotes the principal submatrix
whose $(a,b)$ entry is $x_{i_a i_b}$. Within each block we again
number the rows and columns from $1$ to $m$.

\emph{Hadamard's inequality.} For a square matrix $X$ with rows $x_i$,
\begin{equation}\label{eq:had}
 |\det X|\leq\prod_i\|x_i\|.
\end{equation}
Here $\|\cdot\|$ denotes the Euclidean norm. For nonzero rows equality
holds precisely when the rows are pairwise orthogonal.

\emph{Schur complement.} If $H$ is nonsingular, then
\begin{equation}\label{eq:schur}
 \det\begin{pmatrix}H&Y\\Z&D_0\end{pmatrix}
 =\det H\det(D_0-ZH^{-1}Y).
\end{equation}
The second determinant is obtained by eliminating $Z$ using the
rows of $(H\ \ Y)$.

\emph{Cofactor expansion.} Write $X(i\mid j)$ for the matrix obtained
by deleting row $i$ and column $j$. The cofactor of $x_{ij}$ is
$\cof_{ij}(X)=(-1)^{i+j}\det X(i\mid j)$, with empty determinant one.
If $X'$ is obtained by adding $\delta$ to $x_{ij}$, expansion along
row $i$ gives
\begin{equation}\label{eq:change}
 \det X'=\det X+\delta\,\cof_{ij}(X).
\end{equation}

\emph{Fischer's inequality.} Partition the rows of a real matrix $X$
into $b$ groups and denote the corresponding matrices, with all
columns retained, by $X_i$. The diagonal blocks of the row Gram
matrix $XX^\top$ are $X_iX_i^\top$. Consequently,
\begin{equation}\label{eq:fischer}
 \det(XX^\top)\leq\prod_{i=1}^b\det(X_iX_i^\top).
\end{equation}

\emph{Weighted determinant inequalities.} Let $W$ be real symmetric
positive definite and $G$ real symmetric positive semidefinite, both
of order $m$. Write $\|z\|_W^2=z^\top Wz$. For a square matrix $Z$
of order $m$ with columns $z_j$, we have
\begin{equation}\label{eq:weighted}
\begin{aligned}
 |\det Z|^2&\leq\frac{\prod_{j=1}^m\|z_j\|_W^2}{\det W},\\
 \det G&\leq\frac{1}{\det W}
          \left(\frac{\tr(WG)}{m}\right)^m .
\end{aligned}
\end{equation}
The first inequality follows by applying \eqref{eq:had} to the columns
of $W^{1/2}Z$. For the second, the eigenvalues of $W^{1/2}GW^{1/2}$
are nonnegative with sum $\tr(WG)$ and product $\det W\det G$.
Apply the arithmetic--geometric mean inequality.

\section{A General Upper Bound and Its Equality Conditions}\label{sec:equal}

Applying Hadamard's inequality \eqref{eq:had} to the matrix
$2I_n+2S-R$ in \eqref{eq:problemRS} gives the upper bound $3^n$.
We first determine when equality holds.

\begin{lemma}\label{lem:orthogonal}
For every admissible pair $(S,R)$ in \eqref{eq:problemRS}, $q\leq3^n$.
Equality holds if and only if $n=3$ and, up to a simultaneous
permutation of rows and columns, $S=C_3$ and $R=C_3^\top$.
\end{lemma}

\begin{IEEEproof}
Each row of $2I_n+2S-R$ has diagonal entry $2$. Its squared norm is
$5$ if the row of $S$ is zero or if the ones of $S$ and $R$ coincide
in that row. Otherwise its squared norm is $4+4+1=9$. By
\eqref{eq:had}, equality requires that every row have norm three and
that the rows be mutually orthogonal. In particular, $S$ is a
permutation matrix and its support is disjoint from that of $R$.

Follow two consecutive arrows $i\to j\to k$ of $S$. If $k=i$,
rows $i$ and $j$ have entries $2$ in columns $i$ and $j$ and their
entries $-1$ occur in distinct other columns. Their inner product
is eight. If $k\neq i$, the inner product is
\[
 4-2r_{ik}-2r_{ji}=0 .
\]
Thus $r_{ik}=r_{ji}=1$. Let $k\to\ell$ be the next arrow of $S$.
The same argument on rows $j,k$ gives $r_{j\ell}=1$. Since
$r_{ji}=1$, we have $\ell=i$. Consequently all cycles of $S$ have
length three and $R=S^\top$. A single cycle in $R$ forces $n=3$.
Conversely, for $S=C_3$ and $R=C_3^\top$, put $X=2I_3+2S-R$.
Then
\begin{equation}\label{eq:orthogonal}
 X=
 \begin{pmatrix}2&2&-1\\-1&2&2\\2&-1&2\end{pmatrix},
 \quad XX^\top=9I_3.
\end{equation}
Hence $|\det X|=27$.
\end{IEEEproof}

The argument up to $R=S^\top$ uses only the fact that $R$ is a
permutation with zero diagonal. Even under this relaxation, equality
is impossible if $3\nmid n$. When $n=3k$, the only equality pattern
up to relabeling is
\[
 S=C_3^{\oplus k},\qquad R=(C_3^\top)^{\oplus k}.
\]
For $k>1$ each set of three indices is invariant under $R$. This is
precisely where the ring constraint prevents equality. We conclude that
\[
 T_3=27,\qquad T_n<3^n\quad(n\neq3).
\]

For $k>1$, forming a single cycle requires redirecting at least one
arrow in each of the $k$ cycles of $R$. We keep two arrows in each cycle and
redirect the third. This construction explains both the occurrence of
three in \eqref{eq:sharp} and the change in the determinant caused by
joining the blocks.

\section{Constructions of Binary Ring FCSRs With Large Connection Integers}\label{sec:construct}

We construct matrices attaining \eqref{eq:sharp} for $n\geq3$,
$n\neq7$. For $n=3k$, we take $S=C_3^{\oplus k}$ and join
the $k$ cycles of $S^\top$ into a single cycle to obtain $R$.
We then evaluate the determinant by eliminating blocks of order
three. For $n=3k+1$ and $n=3k+2$, the same elimination
allows us to compare two choices for the final block. We then
derive a common formula $Q_n$ for the three constructions, proving
$T_n\geq Q_n$.

\subsection{Joining Cycles of Length Three}

\begin{example}\label{ex:six}
Let $S=C_3\oplus C_3$. For $R_0=S^\top$, the determinant is
$27^2=729$ by \eqref{eq:orthogonal}, but the two cycles of $R_0$ are
\[
 1\to3\to2\to1,\qquad 4\to6\to5\to4.
\]
Interchanging the destinations of the arrows leaving $1$ and $4$
gives $1\to6$ and $4\to3$. The resulting cycle is
$1\to6\to5\to4\to3\to2\to1$, so $R=P^{-1}$. We obtain
\begin{equation}\label{eq:six}
 2I_6+2S-R=
 \left(\begin{array}{rrr|rrr}
 2&2&0&0&0&-1\\
 -1&2&2&0&0&0\\
 2&-1&2&0&0&0\\ \hline
 0&0&-1&2&2&0\\
 0&0&0&-1&2&2\\
 0&0&0&2&-1&2
 \end{array}\right).
\end{equation}
Each diagonal block differs from $X$ in \eqref{eq:orthogonal} only
in position $(1,3)$. The entries $-1$ in positions $(1,6)$ and
$(4,3)$ record the new arrows.
\end{example}

For $n=3k$, $k\geq2$, take $S=C_3^{\oplus k}$. In each block keep
the arrows $3\to2\to1$ in local coordinates. Direct the first index of
each block to the last index of the preceding block, with the last
block preceding the first. This gives $R=P^{-1}$ by changing just
$k$ arrows. For example, at order nine the new arrows are $1\to9$,
$4\to3$ and $7\to6$. To compute the determinant for arbitrary $k$,
we describe the part of $R$ inside each block of $S$.

\begin{definition}\label{def:standard}
Let $\mathcal I$ be the index set of a diagonal block of $S$ of
order $m$. Write
\begin{equation}\label{eq:internal}
 M=(2I_n+2S-R)(\mathcal I)
   =2(I_m+S(\mathcal I))-R(\mathcal I).
\end{equation}
Let $r$ denote the number of \emph{zero rows} of $R(\mathcal I)$.
Since $R(\mathcal I)$ is a square partial permutation matrix, it
also has $r$ \emph{zero columns}. In each such row or column, the
unique 1 of $R$ lies outside $R(\mathcal I)$.
We call the block a \emph{standard block of order three}, or
simply a \emph{standard block}, if $S(\mathcal I)=C_3$, $r=1$ and
$R(\mathcal I)$ has no 1 in common with $C_3$.
\end{definition}

If $m<n$, a walk of $m$ steps within $\mathcal I$ would repeat an
index and form a proper cycle of $R$. Hence
\begin{equation}\label{eq:nil}
 R(\mathcal I)^m=0,\qquad r\geq1\quad(m<n).
\end{equation}
In a standard block the two ones of $R(\mathcal I)$ must occupy two
of the three positions of $C_3^\top$. A cyclic relabeling makes
$R(\mathcal I)=J_3^\top$. Its first row and third column are zero,
and the internal matrix is
\begin{equation}\label{eq:M3}
 M_3=2I_3+2C_3-J_3^\top
     =\begin{pmatrix}2&2&0\\-1&2&2\\2&-1&2\end{pmatrix}.
\end{equation}
Both blocks in \eqref{eq:six} are standard.

\subsection{Elimination of a Standard Block}

An arrow of $R$ joining two blocks contributes a summand $-1$ in
$2I_n+2S-R$. We call this summand a \emph{connection term}. The
same term will be used for the summand that replaces a sequence of
these arrows after elimination.

\begin{definition}\label{def:eliminate}
With at least two blocks present, place a standard block first by
a simultaneous permutation of rows and columns. Write the current
matrix of order $d$ as
\[
 X=\begin{pmatrix}M_3&Y\\ Z&D_0\end{pmatrix}.
\]
To \emph{eliminate the standard block} means to replace $X$ by the
matrix of order $d-3$
\begin{equation}\label{eq:eliminate}
 D'=D_0-ZM_3^{-1}Y
\end{equation}
and extract the factor $\det M_3=24$ from $\det X$. For the next
elimination the current matrix is $D'$.
\end{definition}

\begin{lemma}\label{lem:elim}
Suppose the only nonzero entries of $Y$ and $Z$ are $y_{1j}=-b$
and $z_{i3}=-a$, respectively. Elimination adds $ab/8$ to entry
$(i,j)$ of $D_0$ and changes no other entry. If the cycle of $R$
passes through $h$ successive standard blocks between two retained
indices, their elimination extracts $24^h$ and gives the connection term
\begin{equation}\label{eq:delta}
 \delta=-(-1/8)^h .
\end{equation}
Here $h=0$ denotes a direct connection between retained blocks.
\end{lemma}

\begin{IEEEproof}
Row 1 and column 3 are the unique zero row and zero column of
$R(\mathcal I)$, respectively. Thus only $(M_3^{-1})_{31}$ is
needed. By cofactor expansion,
\[
 \det M_3=24,\quad
 (M_3^{-1})_{31}=
 \frac{1}{24}\det\begin{pmatrix}-1&2\\2&-1\end{pmatrix}
 =-\frac18.
\]
The sole contribution to $ZM_3^{-1}Y$ is $-ab/8$ in position $(i,j)$.
Equations~\eqref{eq:schur} and \eqref{eq:eliminate} prove the first
assertion. Along the cycle each block is entered at 3 and left at 1.
Combining an incoming term $-a$ with the next outgoing term $-1$
replaces $-a$ by $a/8$. Starting with $-1$ and iterating gives
\eqref{eq:delta}.
\end{IEEEproof}

In Example~\ref{ex:six}, eliminating the second block adds $1/8$ to
entry $(1,3)$ of the first. Its cofactor is $-3$. Thus
\[
 q=24\det\begin{pmatrix}2&2&1/8\\-1&2&2\\2&-1&2\end{pmatrix}
   =24(24-3/8)=567 .
\]
More generally, retaining one block and eliminating $k-1$ blocks gives
\begin{equation}\label{eq:pure}
 q=24^{k-1}\big(24+3(-1/8)^{k-1}\big)=24^k-(-3)^k .
\end{equation}
For $k=1$ the entry $-1$ in \eqref{eq:orthogonal} gives the same
formula directly.

\subsection{Choice of the Final Block}

Let $n=3k+j$ with $k\geq1$ and $j\in\{1,2\}$. Fix $R=P^{-1}$ and
the first $k-1$ copies of $C_3$ in $S$. On the last $3+j$ indices,
we compare two choices. We can retain one more copy of $C_3$ and
treat the last $j$ indices separately, or use a single block
$C_{3+j}$. We first determine the best choice on the $j$ separate
indices.

Put $x=(-1/8)^k$. Eliminating the $k$ standard
blocks adds $-x$ in position $(1,j)$ of the remaining matrix.

If $j=1$, only $J_1$ is possible and $q=24^k(2-x)$. If $j=2$,
set $(u,v)=(s_{n-1,n},s_{n,n-1})$. Then
\[
 \frac{q}{24^k}
 =\left|\det\begin{pmatrix}2&2u-x\\2v-1&2\end{pmatrix}\right|.
\]
For $(u,v)=(0,0),(0,1),(1,0),(1,1)$ the four values are
$4-x,4+x,6-x,2+x$, respectively. Since $|x|\leq1/8$, the largest
is $6-x$, attained by $J_2$.

It remains to compare $C_3\oplus J_j$ with $C_m$, where $m=3+j$.
After the first $k-1$ blocks are eliminated, the same correction
$\delta=-(-1/8)^{k-1}$ occurs in position $(1,m)$ in both matrices.
We therefore need one determinant and one cofactor for each choice.

\begin{lemma}\label{lem:cof}
Let $M_1=(2)$ and, for $m\geq3$, put $M_m=2I_m+2C_m-J_m^\top$.
Define
\begin{equation}\label{eq:Nc}
 N_m=\det M_m,\qquad c_m=\cof_{1m}(M_m).
\end{equation}
Then $(N_1,c_1)=(2,1)$. With $t_0=1$, $t_1=2$ and
$t_i=2t_{i-1}+2t_{i-2}$ for $i\geq2$, we have for $m\geq3$
\begin{equation}\label{eq:recurrence}
 N_m=t_m+(-1)^{m+1}2^m,\qquad c_m=1-2t_{m-2}.
\end{equation}
\end{lemma}

\begin{IEEEproof}
The tridiagonal matrix $2I_i+2J_i-J_i^\top$ has determinant $t_i$,
as expansion along its last row gives the displayed recurrence.
To obtain $M_m$ add 2 in position $(m,1)$. Deleting row $m$ and
column 1 leaves a lower triangular matrix with diagonal entries 2,
giving the first formula by \eqref{eq:change}.

Now delete row 1 and column $m$. With the lower left entry temporarily
set to zero, the minor has an upper triangular matrix with diagonal
entries $-1$. Restoring the 2 adds $2(-1)^m t_{m-2}$ to this minor.
Multiplication by $(-1)^{1+m}$ proves the second formula.
\end{IEEEproof}

For later use, the recurrence gives
\[
\begin{array}{c|rrrrr}
 m&1&3&4&5&7\\ \hline
 N_m&2&24&28&152&1024\\
 c_m&1&-3&-11&-31&-239
\end{array}
\]

\begin{lemma}\label{lem:merge}
For fixed $R=P^{-1}$ and the first $k-1$ copies of $C_3$ in $S$,
replacing the last $C_3\oplus J_j$ by $C_{3+j}$ decreases $q$ for
$j=1$ and increases $q$ for $j=2$.
\end{lemma}

\begin{IEEEproof}
After eliminating the first $k-1$ blocks, denote the matrices before
and after replacement by $X_m$ and $Y_m$. For $m=5$ they are
\[
 X_5=\left(\begin{array}{rrr|rr}
 2&2&0&0&\delta\\-1&2&2&0&0\\2&-1&2&0&0\\\hline
 0&0&-1&2&2\\0&0&0&-1&2
 \end{array}\right),\qquad
 Y_5=\begin{pmatrix}
 2&2&0&0&\delta\\-1&2&2&0&0\\0&-1&2&2&0\\
 0&0&-1&2&2\\2&0&0&-1&2
 \end{pmatrix}.
\]
At $\delta=0$, $X_m$ is block lower triangular with determinant
$24t_j$. In $X_m(1\mid m)$ the leading two-by-two block has
determinant $-3$ and the other $j$ diagonal entries in the block
triangular matrix are $-1$. Hence $\cof_{1m}(X_m)=-3$.
Since $Y_m$ is $M_m$ with the correction $\delta$, we get
\[
 \det X_m=24t_j-3\delta,\qquad \det Y_m=N_m+c_m\delta .
\]
The determinants are positive for $-1\leq\delta\leq1/8$. Substitution
gives
\[
 \det Y_m-\det X_m=
 \begin{cases}
 -20-8\delta\leq-12,&m=4,\\
 8-28\delta\geq9/2,&m=5 .
 \end{cases}
\]
The common factor $24^{k-1}$ preserves both signs.
\end{IEEEproof}

Thus for $n=3k+1$ we retain $C_3\oplus J_1$ on the last four
indices. For $n=3k+2$ we replace $C_3\oplus J_2$ by $C_5$ on the
last five indices. For $k=1$, the respective comparisons are
$51>39$ and $183>147$.

\subsection{A Common Formula for the Three Constructions}

\begin{lemma}\label{lem:construction}
Write $n\geq3$ uniquely as $n=3h+m$, where $h\geq0$ and
$m\in\{1,3,5\}$. With $N_m,c_m$ as in \eqref{eq:Nc}, the value
\begin{equation}\label{eq:Q}
 Q_n=24^hN_m-(-3)^h c_m
\end{equation}
is attained by an element of $\mathcal A_n$. In particular
$T_n\geq Q_n$.
\end{lemma}

\begin{IEEEproof}
Take $R=P^{-1}$, and form $S$ by placing $h$ copies of $C_3$
before a final block $J_1$ for $m=1$ or $C_m$ for $m=3,5$.
Then $A=P+PS$ belongs to $\mathcal A_n$ by Section~\ref{sec:reform}.
The cycle goes from the first index of the last block through the
$h$ triples to its last index. After elimination, only position
$(1,m)$ of $M_m$ changes, by $\delta=-(-1/8)^h$. When $h=0$ the
term $-1$ comes directly from $-R$. As $N_m>|c_m|$, we obtain
\[
 q=24^h|N_m+\delta c_m|=24^hN_m-(-3)^hc_m.
\]
\end{IEEEproof}

For $n=3k,3k+1,3k+2$ the pairs $(h,m)$ are $(k-1,3)$, $(k,1)$
and $(k-1,5)$, respectively. These give precisely the three expressions
in \eqref{eq:sharp}. For example, $S=C_3\oplus C_5$ at order eight
gives $Q_8=24(152-31/8)=3555$.

For $n\geq3$, the only exception to $T_n=Q_n$ is $n=7$.
Here $Q_7=2\cdot24^2-9=1143$, whereas $S=C_7$ and $R=C_7^\top$
give $N_7-c_7=1263=T_7$ by Table~\ref{tab:small}.

\section{A Unified Proof of the Sharp Upper Bound}\label{sec:upper}

Table~\ref{tab:small} settles Theorem~\ref{thm:max} for $2\leq n\leq7$.
Throughout this section and the appendices, let $n\geq8$.
The constructions in Section~\ref{sec:construct} give $T_n\geq Q_n$.
By \eqref{eq:problemRS}, it remains to prove
\begin{equation}\label{eq:target}
 q=\big|\det(2I_n+2S-R)\big|\leq Q_n
\end{equation}
for every admissible pair $(S,R)$.

Whenever at least two blocks remain, Lemma~\ref{lem:elim} applies
to any standard block. Each elimination extracts a factor of $24$
and reduces the order by three. Thus, with $\beta=\sqrt[3]{24}$,
the normalized determinant $q/\beta^n$ is unchanged.

In Section~\ref{sec:reduce}, we first show that $q=Q_n$ if all
blocks are standard. Otherwise, we eliminate all standard blocks
and use Fischer's inequality to bound $q/\beta^n$ by a product
with one factor for each remaining block.

Section~\ref{sec:local} bounds these factors according to the type
and order of each block, using the determinant estimates in
Appendices~\ref{app:a} and~\ref{app:b}. For a cycle of order five
with $r=1$, Appendix~\ref{app:five} gives a sharper product bound
when another block remains.

Section~\ref{sec:combine} compares the product with $Q_n/\beta^n$.
Let $p$ count the remaining blocks whose orders in $S$ are not
divisible by three. For $p=0$ or $p\geq2$, the bounds give $q<Q_n$.
For $p=1$, only a few configurations remain to be checked. In each,
the unique block of order not divisible by three occurs alone or
with one other block. Appendix~\ref{app:c} supplies the estimates
for these configurations.

\subsection{From an Arbitrary Pair to a Product of Determinants}
\label{sec:reduce}

Suppose first that $S$ consists of $k$ standard blocks. Then $n=3k$.
After a cyclic relabeling within each block, the cycle of $R$
traverses each block in the local order $3\to2\to1$. Eliminating $k-1$ blocks
as in \eqref{eq:pure} gives $q=24^k-(-3)^k=Q_n$.

Otherwise, let $g$ be the number of standard blocks and let
$\mathcal I_1,\ldots,\mathcal I_b$ be the index sets of the other
blocks of $S$. Then $b\geq1$ and
\[
 m_i=|\mathcal I_i|\quad(1\leq i\leq b),\qquad
 n=3g+\sum_{i=1}^b m_i .
\]
We eliminate the $g$ standard blocks. To trace the cycle of $R$,
we label the rows and columns of each $R(\mathcal I_i)$ by their
original indices in $\mathcal I_i$.

Let $u\in\mathcal I_i$ index a zero row of $R(\mathcal I_i)$.
Starting at $u$, follow the cycle of $R$ until it next reaches a
retained index $v\in\mathcal I_j$. The cycle enters $\mathcal I_j$
from outside, so $v$ indexes a zero column of $R(\mathcal I_j)$.
Tracing the cycle backwards gives the inverse correspondence.
Thus the zero rows and zero columns are paired bijectively.

Let $h$ count the standard blocks traversed from $u$ to $v$,
with $h=0$ for a direct arrow. By Lemma~\ref{lem:elim}, the
connection term at $(u,v)$ satisfies
\[
 \delta=-(-1/8)^h,\qquad
 |\delta|\leq
 \begin{cases}
  1,&i\ne j,\\
  1/8,&i=j.
 \end{cases}
\]
For $i=j$, we call $\delta$ a \emph{return term}. In this case
$h\geq1$ since a direct arrow $u\to v$ would contradict the zero
row at $u$. If $b\geq2$, the cycle induced by $R$ on the retained
indices connects each remaining block to at least one other block.

The next lemma reduces a particular three-by-three block to order
two. This improves the Gram determinant bound in Appendix~\ref{app:small}.

\begin{lemma}\label{lem:K}
Suppose $S(\mathcal I)=C_3$, $r=2$, and $R(\mathcal I)$ and $C_3$
have disjoint supports. The internal matrix can be replaced by
\[
 K=\begin{pmatrix}4&6\\6&4\end{pmatrix}
\]
without changing the absolute determinant or the incoming and
outgoing connection terms.
\end{lemma}

\begin{IEEEproof}
By a cyclic relabeling we can place the sole 1 of $R(\mathcal I)$
in position $(1,3)$. Reorder the three columns locally as $3,1,2$.
The internal matrices before and after this reordering are
\[
 \begin{pmatrix}2&2&-1\\0&2&2\\2&0&2\end{pmatrix}
 \ \longrightarrow\
 \begin{pmatrix}-1&2&2\\2&0&2\\2&2&0\end{pmatrix}.
\]
The first row and column on the right have no connection terms,
since both contain the internal entry $-1$. Add twice the first row
to each of rows two and three. Expansion along the first column
extracts $-1$ and leaves $K$. All connection terms, including
return terms, stay with the two surviving rows and columns.
\end{IEEEproof}

Let $D$ be the matrix obtained after eliminating the standard
blocks and applying Lemma~\ref{lem:K} wherever possible.
Let $X_i$ consist of the rows of $D$ from block $i$, with all
columns retained. For a block reduced to $K$, $X_i$ has two rows
but its original order is $m_i=3$. Put
\[
 V_i=\sqrt{\det(X_iX_i^\top)},\qquad a_i=V_i/\beta^{m_i}.
\]
The diagonal blocks of $DD^\top$ are precisely the matrices
$X_iX_i^\top$. Applying Fischer's inequality~\eqref{eq:fischer}
to $DD^\top$ and using $q=24^g|\det D|$ and $\beta^3=24$ gives
\begin{equation}\label{eq:product}
 \frac{q}{\beta^n}
   =\frac{|\det D|}{\beta^{\sum_i m_i}}
   \leq \prod_{i=1}^b a_i .
\end{equation}

\subsection{Bounds for the Remaining Blocks}\label{sec:local}

\begin{lemma}\label{lem:local}
For each remaining block, $a_i$ is strictly less than the bound
in Table~\ref{tab:local} for its type and residue $m_i\bmod 3$.
\end{lemma}

\begin{table}[!htbp]
\centering
\caption{Strict upper bounds for the factors in \eqref{eq:product}}
\label{tab:local}
\small
\renewcommand{\arraystretch}{1.14}
\begin{tabular*}{0.70\linewidth}{@{\extracolsep{\fill}}clc@{}}
\toprule
$m_i\bmod 3$&Remaining block&Bound on $a_i$\\
\midrule
0&$K$&0.94\\
0&All others&0.86\\
\midrule
1&$J_1$ or $C_7$&0.78\\
1&All others&0.69\\
\midrule
2&$J_2$&0.78\\
2&$C_5$ with $r\geq2$&0.83\\
2&$C_5$ with $r=1$&0.884\\
2&All others&0.74\\
\bottomrule
\end{tabular*}
\end{table}

\begin{IEEEproof}
By Appendix~\ref{app:unit}, replacing each connection term in $X_i$
by a unit column cannot decrease the Gram determinant.
Appendix~\ref{app:small} gives the bounds for $J_1,J_2,C_2,C_3$ and $K$.
For the remaining blocks we use \eqref{eq:weighted}.
Appendix~\ref{app:path} gives $a_i<0.72$ for $J_3$ and $a_i<0.69$
for longer paths. Appendices~\ref{app:trace} and~\ref{app:long}
give the bounds for cycles of order at least four. Grouping these
bounds by $m_i\bmod 3$ gives Table~\ref{tab:local}.
\end{IEEEproof}

Among the blocks whose orders are not divisible by three, the
largest bound in Table~\ref{tab:local} occurs for $C_5$ with $r=1$.
Suppose block $i_0$ is such a block and at least one other block
remains. Exactly one connection leaves this block and one enters
it. Thus the Laplace expansion along its five rows involves only
the determinant of the internal matrix and one of its cofactors.
The joint estimate in Corollary~\ref{cor:five} of
Appendix~\ref{app:five} gives
\begin{equation}\label{eq:onefive}
 \frac{q}{\beta^n}
 \leq \frac{\sqrt{24065}}{\beta^5}\prod_{i\ne i_0}a_i
 <0.78\prod_{i\ne i_0}a_i .
\end{equation}
For example, suppose that both remaining blocks are copies of
$C_5$ with $r=1$. Applying \eqref{eq:onefive} to one of them
reduces the bound from $0.884^2$ to $0.78\cdot0.884$.

\subsection{Combining the Estimates}\label{sec:combine}

\begin{IEEEproof}[Completion of the proof of Theorem~\ref{thm:max}]
Write $n=3k+j$, where $j\in\{0,1,2\}$. The right-hand side of \eqref{eq:sharp} equals the
construction value $Q_n$ in \eqref{eq:Q}. Dividing by $\beta^n$ gives
\begin{equation}\label{eq:targets}
 \frac{Q_n}{\beta^n}=
 \begin{cases}
 1-(-1/8)^k,&j=0,\\
 (2-(-1/8)^k)/\beta,&j=1,\\
 (152+31(-1/8)^{k-1})/\beta^5,&j=2 .
 \end{cases}
\end{equation}
For $j=0,1$, we have $k\geq3$. The term $-(-1/8)^k$ is positive
for odd $k$ and is smallest at $k=4$ among even $k$. In particular,
$Q_{3k}/24^k\geq4095/4096$. For $j=2$, we have $k\geq2$ and the
minimum occurs at $k=2$. Using $\beta<2.88450$, we obtain
\begin{equation}\label{eq:threshold}
 \frac{Q_n}{\beta^n}>b_j,\qquad
 (b_0,b_1,b_2)=(0.94,0.693,0.74).
\end{equation}
Thus any bound $q/\beta^n\leq b_j$ implies $q<Q_n$. When equality
is possible, we compare $q$ directly with $Q_n$ in \eqref{eq:Q}.

By Section~\ref{sec:reduce}, it remains to consider $b\geq1$.
Since $n=3g+\sum_i m_i$, only the $p$ remaining blocks with
$m_i\not\equiv0\pmod 3$ contribute to $j=n\bmod 3$.
Every factor in Table~\ref{tab:local} is less than one.
We may therefore omit factors when bounding the product from above.

\emph{Case 1. $p=0$.}
Here $j=0$ and each factor is less than $0.94=b_0$.
Hence $q<Q_n$ by \eqref{eq:threshold}.

\emph{Case 2. $p\geq2$.}
If one of these $p$ blocks is $C_5$ with $r=1$, apply
\eqref{eq:onefive} to it. Each of the other $p-1$ factors is less
than $0.884$, so we retain just one. Otherwise, any two of the $p$
factors are each less than $0.83$. Thus
\[
 \frac{q}{\beta^n}<
 \max\{0.78\cdot0.884,\,0.83^2\}=0.68952<b_j.
\]

\emph{Case 3. $p=1$.}
The unique block of order not divisible by three has residue $j=1$
or $2$. If two or more other blocks remain, their product is less
than $0.94^2$. If at least one other block differs from $K$, that
product is less than $0.86$. In either case it is less than
$z=\max\{0.94^2,0.86\}=0.8836$. Using \eqref{eq:onefive} for
$C_5$ with $r=1$ and Table~\ref{tab:local} otherwise gives
\[
 \frac{q}{\beta^n}<
 \begin{cases}
 0.78z<0.693=b_1,&j=1,\\
 0.83z<0.74=b_2,&j=2.
 \end{cases}
\]

It remains to consider the block of residue $j$ alone or with
one $K$. If the bound for this block in Table~\ref{tab:local}
is at most $b_j$, then \eqref{eq:threshold} gives $q<Q_n$.
Table~\ref{tab:final} lists the other possibilities. With one $K$,
the bound $0.7332=0.78\cdot0.94$ follows from \eqref{eq:product}
for $J_2$ and \eqref{eq:onefive} for $C_5$ with $r=1$.
Appendix~\ref{app:c} gives the remaining estimates.

Thus $q\leq Q_n$ in every case. Together with
Lemma~\ref{lem:construction}, this gives $T_n=Q_n$.
\end{IEEEproof}

\begin{table}[!htbp]
\centering
\caption{Remaining configurations in Case 3. Decimals are strict upper bounds on $q/\beta^n$.}
\label{tab:final}
\small
\renewcommand{\arraystretch}{1.14}
\begin{tabular*}{0.76\linewidth}{@{\extracolsep{\fill}}lccc@{}}
\toprule
Block&Alone&With one $K$&Appendix\\
\midrule
$J_1$&$q=Q_n$&0.69&\ref{app:short}\\
$C_7$&0.691&0.691&\ref{app:repair}\\
$J_2$&0.74&0.7332&\ref{app:short}\\
$C_5$, $r\geq2$&0.735&0.735&\ref{app:repair}\\
$C_5$, $r=1$&$q\leq Q_n$&0.7332&\ref{app:five}\\
\bottomrule
\end{tabular*}
\end{table}

\section{Conclusion}\label{sec:end}

In this paper, we have determined the extremal values of the
magnitude of the connection integer for binary ring FCSRs meeting
the optimal hardware criteria of a critical path length of at most
one and a fan-out of at most two.

For $n\geq5$, the minimum of $1$ is attained with three
additional feedbacks for even $n$ and four for odd $n$.

For $n\geq3$ and $n\neq7$, the three main constructions attain
the maximum
\[
 T_n=
 \begin{cases}
 24^k-(-3)^k,&n=3k,\\
 2\cdot24^k-(-3)^k,&n=3k+1,\\
 152\cdot24^{k-1}+31(-3)^{k-1},&n=3k+2.
 \end{cases}
\]
The two exceptional values are $T_2=5$ and $T_7=1263$.

In the Fibonacci and Galois representations, the magnitude of the
connection integer has either $n$ or $n+1$ bits. In the ring
representation, the maximum bit length is approximately $1.5283n$.
The corresponding asymptotically sharp lower bound on the number
of main register cells is
\[
 n\geq \frac{3}{\log_2 24}\log_2 q-O(1).
\]

An interesting open problem is to determine, for a given positive
odd integer $q$, the minimum number of main register cells required
to realize a binary ring FCSR with a connection integer of
magnitude $q$ under the same hardware criteria, and to give an
explicit construction attaining this minimum.

\section*{Acknowledgment}
During preparation and revision of this manuscript, the authors used OpenAI Codex to assist with mathematical derivations, computational verification and language editing. The authors take full responsibility for the accuracy, originality, and integrity of the manuscript.

\appendices

\section{Determinant Estimates for Small Blocks and Paths}\label{app:a}

\subsection{Replacing a Connection by a Unit Column}\label{app:unit}

Fix $i$ and write $\mathcal I=\mathcal I_i$, $m=|\mathcal I|$,
$V=V_i$ and $a=V/\beta^m$. For a block that has not been reduced
to $K$, let
\[
 M=2(I_m+S(\mathcal I))-R(\mathcal I).
\]
This is the internal matrix before any return terms are added. Then
\begin{equation}\label{eq:unit}
 V^2\leq\det G,\qquad
 G=MM^\top+I_m-R(\mathcal I)R(\mathcal I)^\top.
\end{equation}
For the block $K$ of Lemma~\ref{lem:K}, the same bound holds with
$G=KK^\top+I_2$ and $m=3$.

\begin{IEEEproof}
Consider a connection term $\delta$ in row $u$ and column $j$ of
$X_i$. Subtract $\delta$ from that entry and append a column with
a single $1$ in row $u$ and zeros elsewhere. For a return term,
this restores the original internal entry. We show that each
replacement preserves or increases the Gram determinant.

The rows are initially independent since $q$ is odd and $D$ is
nonsingular. After each replacement, the appended column forces the
coefficient of row $u$ in any linear dependence to vanish. The
remaining rows are still independent.

For a connection to another block, all the other entries of column
$j$ in this row group are zero. The only change in the Gram matrix
is an increase of $1-\delta^2\geq0$ in entry $(u,u)$. Its cofactor
is positive, so \eqref{eq:change} shows that the determinant cannot
decrease.

For a return term, let $x$ be the current row $u$ and let $Y$
consist of the other rows. Denote the row obtained by subtracting
$\delta$ in column $j$ by $x_0$. The orthogonal projection onto the
orthogonal complement of the row space of $Y$ is
\[
 \Pi=I-Y^\top(YY^\top)^{-1}Y.
\]
By the Schur complement formula \eqref{eq:schur}, the current Gram
determinant is $\det(YY^\top)\|x\Pi\|^2$. If $x$ is the only row,
we take $\Pi=I$ and $\det(YY^\top)=1$. Put $\ell=\|x_0\Pi\|$. Since
$|\delta|\leq 1/8$, we have $\|x\Pi\|\leq \ell+1/8$. After the
replacement, the rows in $Y$ acquire a zero in the last column and
$x$ becomes $(x_0,1)$. The new Gram determinant is therefore
$\det(YY^\top)(\ell^2+1)$.

For an unreduced block, row $u$ of $R(\mathcal I)$ is zero. Hence
$x_0$ has at most two nonzero entries, both equal to $2$ when present,
and $\ell\leq\sqrt{8}$. For $K$, denote the other row by $y$. Then
$\ell\leq\|x_0-y\|$. Before adding the connections, the rows of $K$
differ by $(2,-2)$ up to sign. If the connection of $y$ is external
or has already been replaced, $\|x_0-y\|^2\leq 8+1$. If it is a
return term, $\|x_0-y\|\leq\sqrt{8}+1/8<3$. Thus in all cases
\[
 \|x\Pi\|^2-\ell^2\leq \ell/4+1/64<1.
\]
Thus the new Gram determinant is at least the original one.

Since $R(\mathcal I)$ is a partial permutation matrix,
$I_m-R(\mathcal I)R(\mathcal I)^\top$ is diagonal with ones precisely
at the zero rows of $R(\mathcal I)$. This is the contribution of the
appended columns to the Gram matrix. For $K$ both rows acquire a
unit column.
\end{IEEEproof}

For example, if $S(\mathcal I)=J_2$ and $R(\mathcal I)=J_2^\top$,
the first row of $R(\mathcal I)$ is zero. After the replacement,
deleting zero columns gives
\[
 X'=\begin{pmatrix}2&2&1\\-1&2&0\end{pmatrix},\qquad
 G=X'(X')^\top=\begin{pmatrix}9&2\\2&5\end{pmatrix}.
\]
Consequently, $V^2\leq 41$.

\subsection{Blocks of Orders One and Two and Cycles of Order Three}
\label{app:small}

For $J_1$, \eqref{eq:unit} gives $G=(5)$. For $J_2$ and $C_2$,
$R(\mathcal I)^2=0$ since $2<n$. The three possibilities for
$R(\mathcal I)$ give the following values by \eqref{eq:unit}.
\[
\begin{array}{c|ccc}
 R(\mathcal I)&0&J_2^\top&J_2\\ \hline
 \det G\ \text{for }J_2&29&41&21\\
 \det G\ \text{for }C_2&17&9&9
\end{array}
\]
These values give
\[
\begin{aligned}
 a&\leq\sqrt{5}/\beta<0.78 &&\quad\text{for }J_1,\\
 a&\leq\sqrt{41}/\beta^2<0.78 &&\quad\text{for }J_2,\\
 a&\leq\sqrt{17}/\beta^2<0.50 &&\quad\text{for }C_2.
\end{aligned}
\]

Now consider a remaining $C_3$ that has not been reduced to $K$.
If $R(\mathcal I)$ and $C_3$ have a common $1$, the corresponding
diagonal entry of $G$ is $5$, and the other two are at most $9$.
Hadamard's inequality gives $\det G\leq 5\cdot 9^2$. Otherwise,
$r\geq1$ since $3<n$. Blocks with $r=1$ have been eliminated and
those with $r=2$ have been reduced to $K$. Thus $r=3$, and $G$
has diagonal entries $9$ and off-diagonal entries $4$. Its eigenvalues
are $17,5,5$, giving $\det G=425$. For $K$, the diagonal and
off-diagonal entries of $KK^\top+I_2$ are $53$ and $48$, respectively.
In both cases $m=3$. Hence
\[
 a\leq\frac{\sqrt{425}}{24}<0.86\quad\text{for }C_3,\qquad
 a\leq\frac{\sqrt{505}}{24}<0.94\quad\text{for }K.
\]
For the block in Lemma~\ref{lem:K}, applying \eqref{eq:unit}
before the reduction would give $\sqrt{545}/24$ in place of
$\sqrt{505}/24$.

\subsection{A Second-Order Recurrence for Path Blocks}\label{app:path}

For larger paths and cycles, \eqref{eq:unit} and \eqref{eq:weighted}
give, for any positive definite weight matrix $W$ of order $m$,
\begin{equation}\label{eq:normalized-trace}
 a^2\leq\frac{\det G}{\beta^{2m}}
 \leq\frac{1}{\det W}
       \left(\frac{\operatorname{tr}(WG)}{m\beta^2}\right)^m.
\end{equation}
For $S(\mathcal I)=J_m$, we prove $a<0.72$ for $m=3$ and
$a<0.69$ for $m\geq4$.
The last row of $J_m$ is zero, so we modify the last row and column
of a symmetric Toeplitz weight.

\subsubsection{Choice of the weight and its determinant}
Set
\[
 \rho_0=1,\quad \rho_1=-1/3,\quad
 \rho_j=(\rho_{j-2}-\rho_{j-1})/4\quad(j\geq2).
\]
Define the symmetric matrix $W=(w_{ij})$ by
\[
 \begin{aligned}
 w_{ij}&=\rho_{|i-j|} &&(1\leq i,j<m),\\
 w_{im}=w_{mi}&=\tfrac53\rho_{m-i} &&(1\leq i<m),\\
 w_{mm}&=\tfrac{11}{6}.
 \end{aligned}
\]

Add $5/12$ times the difference of rows $m-1$ and $m-2$ to
row $m$, and perform the same operation on the columns.
The recurrence makes the first $m-2$ entries of the last row zero.
Since $\rho_1=-1/3$ and $\rho_2=1/3$, the last two entries become
$0$ and $37/27$, respectively.
For $i=m-1,\ldots,3$, repeat the operation on row and column $i$
using $i-1$ and $i-2$ with coefficient $1/4$. The same recurrence
annuls the entries in columns $1,\ldots,i-2$, and
\[
 \rho_1+\tfrac14(\rho_0-\rho_1)=0,\qquad
 \rho_0+\tfrac14(\rho_1-\rho_2)=\tfrac56.
\]
These determinant-preserving congruences reduce $W$ to
\[
 \begin{pmatrix}1&-1/3\\-1/3&1\end{pmatrix}
 \oplus \tfrac56 I_{m-3}\oplus \left(\tfrac{37}{27}\right),
\]
where the middle block is absent for $m=3$. Thus $W$ is
positive definite and
\begin{equation}\label{eq:path-weight}
 \det W=\frac{8}{9}\left(\frac56\right)^{m-3}\frac{37}{27}
       =\frac{296}{243}\left(\frac56\right)^{m-3}.
\end{equation}

\subsubsection{Estimate of the trace}
Put $B=I_m+J_m$ and $Y=(y_{ij})=WB$. Expanding \eqref{eq:unit}
cancels $R(\mathcal I)R(\mathcal I)^\top$ and gives
\[
 G=4BB^\top+I_m-2BR(\mathcal I)^\top-2R(\mathcal I)B^\top.
\]
The tridiagonal matrix $4BB^\top+I_m$ has diagonal entries
$9,\ldots,9,5$ and adjacent off-diagonal entries $4$. Let the
primed sum run over all positions $(i,j)$ where $R(\mathcal I)$
has a $1$. Since this sum of $y_{ij}$ equals
$\operatorname{tr}(YR(\mathcal I)^\top)$, we obtain
\begin{align*}
 \operatorname{tr}(WG)
 &=9(m-1)+\frac{55}{6}
   -8\left(\frac{m-2}{3}+\frac59\right)\\
 &\quad -4\sum_{i,j}' y_{ij}\\
 &=\frac{19m}{3}+\frac{19}{18}-4\sum_{i,j}' y_{ij}.
\end{align*}
Only negative terms in the primed sum can increase the trace.
The recurrence gives $\rho_2=1/3$, $\rho_3=-1/6$ and, by induction,
$|\rho_j|\leq1/6$ for $j\geq3$. Thus $y_{i1}=w_{i1}\geq-1/3$.

For $j\geq2$, $y_{ij}=w_{ij}+w_{i,j-1}$. Both $y_{j-1,j}$ and
$y_{jj}$ are positive. For $i\notin\{j-1,j\}$, put
$\ell=\min\{|i-j|,|i-j+1|\}$ and define
\[
 s_\ell=\rho_\ell+\rho_{\ell+1},\qquad
 s'_\ell=\rho_\ell+\tfrac53\rho_{\ell+1}.
\]
For $j<m$ we have $y_{ij}=s_\ell$ if $i<m$ and
$y_{mj}=5s_\ell/3$. For $j=m$ we have $y_{im}=s'_\ell$.
Both sequences satisfy the recurrence for $\rho_j$, with initial
values
\[
 \begin{array}{c|rrrr}
 \ell&1&2&3&4\\ \hline
 s_\ell &0&1/6&-1/24&5/96\\
 s'_\ell&2/9&1/18&1/24&1/288
 \end{array}
\]
The third and fourth terms have absolute value at most $5/96$,
so all terms from the fifth onward have absolute value at most
$5/192<1/24$. Thus $y_{ij}\geq-5/72$ for $j\geq2$.

A negative entry in these columns requires $\ell\geq3$. Its row
then satisfies $i\geq j+3\geq5$ or $i\leq j-4\leq m-4$.
Together the two ranges contain at most $2\max\{m-4,0\}$ rows.
Since $R(\mathcal I)$ has at most one $1$ per row and at most one
in the first column, we conclude that
\[
 \operatorname{tr}(WG)
 \leq\frac{19m}{3}+\frac{43}{18}+\frac59\max\{m-4,0\}.
\]
For $m\geq4$ this yields
\[
 \frac{\operatorname{tr}(WG)}{m}
 \leq\frac{62}{9}+\frac{1}{6m}\leq\frac{499}{72}
 <\frac56\beta^2.
\]
Substituting \eqref{eq:path-weight} into \eqref{eq:normalized-trace}
gives
\[
 a\leq \sqrt{\frac{1125}{2368}}
       \left(\frac{6\operatorname{tr}(WG)}{5m\beta^2}\right)^{m/2}
       <0.69.
\]
For $m=3$, we have $\operatorname{tr}(WG)\leq385/18$ and
$\det W=296/243$. Hence
\[
 a\leq\frac{(385/54)^{3/2}}{24\sqrt{296/243}}<0.72.
\]

\section{Determinant Estimates for Cycle Blocks}\label{app:b}

\subsection{A Circulant Weight Matrix}\label{app:weight}

Let \(S(\mathcal I)=C_m\), where \(m\geq4\), and put \(C=C_m\).
The columns of \(I_m+C\) are cyclic shifts of one another.
We choose a circulant weight matrix so that all these columns
have the same weighted norm. We read the subscripts of
\(\sigma_j,\omega_j,\Delta_j\) modulo \(m\) in \(\{0,\ldots,m-1\}\).

Put \(s=2/3\), \(t=1/4\), and \(d=35/48\).
For real \(z\) with \(|z|<1\), define
\[
 \sigma_j(z)=\frac{z^j+z^{m-j}}{1-z^m},\qquad 0\leq j<m,
\]
and let \(U(z)=(u_{ij}(z))\), where \(u_{ij}(z)=\sigma_{j-i}(z)\).
Define \(W=(w_{ij})\) by
\begin{equation}\label{eq:cycle-weight}
 w_{ij}=\omega_{j-i},\qquad
 \omega_\ell=\frac{9\sigma_\ell(-s)+2\sigma_\ell(t)}{11}.
\end{equation}
Since \(\omega_{m-\ell}=\omega_\ell\), the matrix
\(W=(9U(-s)+2U(t))/11\) is symmetric. To compute its determinant, put
\[
 L=(I_m+sC)(I_m-tC),\quad x=(-s)^m,\quad y=t^m
\]
and \(f=(1-x)(1-y)\). Then \(W\) is positive definite and
\begin{equation}\label{eq:cycle-det}
 \det L=f,\qquad LWL^\top=dI_m,\qquad
 \det W=\frac{d^m}{f^2}.
\end{equation}

Since \(U(z)\) is circulant, \(CU(z)C^\top=U(z)\).
Writing \(\sigma_j=\sigma_j(z)\), we have
\[
 (1+z^2)\sigma_j-z(\sigma_{j-1}+\sigma_{j+1})
 =\begin{cases}
  1-z^2,& j=0,\\
  0,&1\leq j<m.
 \end{cases}
\]
Consequently,
\[
 (I_m-zC)U(z)(I_m-zC)^\top=(1-z^2)I_m.
\]
As the two factors of \(L\) commute, applying this identity
at \(-s\) and \(t\) gives
\begin{align*}
 LWL^\top
 &=\frac5{11}(I_m-tC)(I_m-tC)^\top\\
 &\quad+\frac{15}{88}(I_m+sC)(I_m+sC)^\top.
\end{align*}
The coefficient of \(C+C^\top\) is \(-5t/11+15s/88=0\).
Since \(CC^\top=I_m\), the remaining coefficient is
\(5(1+t^2)/11+15(1+s^2)/88=d\).
In the determinant expansion of \(I_m-zC\), selecting a
cyclic entry in one row forces the same choice in every
successive row. Thus only the identity and the full cycle
contribute, giving \(\det(I_m-zC)=1-z^m\).
It follows that \(\det L=f>0\). The congruence
\(LWL^\top=dI_m\) now proves positive definiteness and yields
the last identity in \eqref{eq:cycle-det}.

\subsection{A Trace Estimate}\label{app:trace}

Let \(G\) be the Gram matrix in \eqref{eq:unit} and \(r\) the number
of zero columns of \(R(\mathcal I)\). Define
\begin{equation}\label{eq:cycle-delta}
 \begin{aligned}
  \alpha_m&=4(\omega_0+\omega_1),\qquad
  \eta_m=2\alpha_m+\omega_0,\\
  \Delta_\ell&=-4(\omega_\ell+\omega_{\ell+1}),\\
  \gamma_m&=\eta_m+\max\{0,\Delta_0,\ldots,\Delta_{m-1}\}.
 \end{aligned}
\end{equation}
Then
\begin{equation}\label{eq:cycle-trace}
 \tr(WG)\leq (m-r)\gamma_m+r\eta_m.
\end{equation}

By \eqref{eq:unit}, \(\tr(WG)\) is the sum of the squared
\(W\)-norms of the columns of \(M\) and the appended unit columns.
Let \(p_j\) denote column \(j\) of \(2(I_m+C)\). Thus
\(p_1=2(e_1+e_m)\) and \(p_j=2(e_j+e_{j-1})\) for \(2\leq j\leq m\),
where \(e_i\) is column \(i\) of \(I_m\).
By \eqref{eq:cycle-weight} and \eqref{eq:cycle-delta},
\begin{equation}\label{eq:cycle-column}
 \|p_j\|_W^2=2\alpha_m,\qquad
 2p_j^\top We_i=-\Delta_{j-i-1}.
\end{equation}
If \((R(\mathcal I))_{ij}=1\), column \(j\) of
\(M=2(I_m+C)-R(\mathcal I)\) is \(p_j-e_i\), with
\[
 \|p_j-e_i\|_W^2=\eta_m+\Delta_{j-i-1}\leq\gamma_m.
\]
There are \(m-r\) such columns. Each of the other \(r\)
columns equals \(p_j\). Pair it with one of the \(r\) unit
columns appended in Appendix~\ref{app:unit}. Each pair
contributes \(2\alpha_m+\omega_0=\eta_m\).
Summing the squared weighted norms over all columns yields
\eqref{eq:cycle-trace}.

Substituting \eqref{eq:cycle-trace} and \eqref{eq:cycle-det}
into \eqref{eq:normalized-trace} gives, for \(a=V/\beta^m\),
\begin{equation}\label{eq:cycle-estimate}
 \begin{aligned}
 a&\leq\frac{[\gamma_m-(\gamma_m-\eta_m)r/m]^{m/2}}
                {\beta^m\sqrt{\det W}}\\
  &\leq f\left(\frac{\gamma_m}{d\beta^2}\right)^{m/2}.
 \end{aligned}
\end{equation}

\subsection{Bounds for Specific Orders}\label{app:long}

For \(m=4\), we have \(\gamma_4=441/85\) and \(f=5525/6912\).
Thus \eqref{eq:cycle-estimate} gives \(a<0.585\).

For \(m=5,7\), we have \(m<n\), so \(r\geq1\) by \eqref{eq:nil}.
Since \(\Delta_\ell=\Delta_{m-1-\ell}\), it suffices to consider
\(0\leq\ell\leq(m-1)/2\). Substituting \eqref{eq:cycle-weight}
into \eqref{eq:cycle-delta} for these indices gives
\begin{equation}\label{eq:cycle-range}
 -\alpha_m=\Delta_0\leq\Delta_\ell\leq\Delta_1
 \leq\frac{\alpha_m}{3}\qquad(m=5,7).
\end{equation}

The first bound in \eqref{eq:cycle-estimate} is nonincreasing
in \(r\) since \(\gamma_m\geq\eta_m\).
For \(m=5\), \eqref{eq:cycle-weight}--\eqref{eq:cycle-delta}
give \(\eta_5<4.946\), \(\gamma_5<5.633\), and \(\det W>0.16126\).
Thus \(a<0.884\) for \(r=1\) and \(a<0.83\) for \(r\geq2\).
For \(m=7\), substituting \(r=1\) in \eqref{eq:cycle-estimate}
gives \(a<0.75\) for all \(r\geq1\).

It remains to treat \(m=6\) and \(m\geq8\). Substituting the
entries of \(W\) into \(\eta_m=9\omega_0+8\omega_1\) and
\(\Delta_\ell\) gives
\begin{align*}
 \eta_m&=5+\frac{6x}{11(1-x)}+\frac{104y}{11(1-y)},\\
 \Delta_\ell
 &=-\frac{12}{11}\,\frac{(-s)^\ell+(-s)^{m-1-\ell}}{1-x}\\
 &\quad-\frac{10}{11}\,\frac{t^\ell+t^{m-1-\ell}}{1-y}.
\end{align*}
Again take \(0\leq\ell\leq(m-1)/2\). If \(\ell\) is even,
\(s^\ell\geq s^{m-1-\ell}\), so \(\Delta_\ell\leq0\).
Suppose now that \(\ell\) is odd.

For even \(m\geq6\), the bounds \(x\leq s^6\) and \(y\leq t^6\)
give \(\eta_m<5.055\). As
\[
 \frac{s^\ell-s^{m-1-\ell}}{1-s^m}\leq s^\ell,
\]
we obtain
\[
 \Delta_\ell\leq\frac{12s^\ell-10t^\ell}{11}\leq\frac12.
\]
The second inequality is an equality at \(\ell=1\), and for
\(\ell\geq3\) it follows from \(12s^3/11<1/2\).

For odd \(m\geq9\), we have \(x<0\) and \(y\leq t^9\).
Thus \(\eta_m<5.001\) and
\(\Delta_1\leq1/2+12s^7/11<0.564\).
On \(3\leq\ell\leq(m-1)/2\), the sum
\(s^\ell+s^{m-1-\ell}\) decreases with \(\ell\). Hence
\[
 \Delta_\ell\leq\frac{12}{11}(s^3+s^5)<0.48.
\]

We conclude that \(\gamma_m<5.58\) in both cases. Also
\(f<1\) for even \(m\) and \(f<1+s^9<1.027\) for odd \(m\).
By \eqref{eq:cycle-estimate} and \(\beta^2>8.32\),
\[
 a<1.027\left(\frac{5.58}{(35/48)\cdot8.32}\right)^{m/2}.
\]
The right-hand side decreases with \(m\). Evaluating it at
\(6,8,10\) gives \(a<0.80\) for \(m=6\), \(a<0.74\) for
\(m=8,9\), and \(a<0.69\) for \(m\geq10\).

\section{Estimates for the Exceptional Configurations}\label{app:c}

After eliminating $g$ standard blocks, we have $q=24^g|\det D|$.
For the short paths in Table~\ref{tab:final}, we evaluate the
determinants directly. For cycles of orders five and seven, we
retain the connection terms that were replaced by unit columns
in Appendix~\ref{app:unit}.

\subsection{Paths of Orders One and Two}\label{app:short}

\emph{A single path.}
If only $J_1$ remains, the single return term accounts for all $g$
eliminated blocks. Hence
\[
 q=24^g\bigl(2-(-1/8)^g\bigr)=Q_n.
\]
If only $J_2$ remains, label its indices $1$ and $2$ in path order.
Let $h_1$ and $h_2$ count the eliminated blocks traversed along
the cycle of $R$ from $1$ to $2$ and from $2$ to $1$, respectively. A direct
step has count zero. Write $x=(-1/8)^{h_1}$ and $y=(-1/8)^{h_2}$.
Since $h_1+h_2=g=(n-2)/3\geq 2$, we have $|xy|\leq 1/64$. Thus
\[
 D=\begin{pmatrix}2&2-x\\-y&2\end{pmatrix},\qquad
 |\det D|=|4+2y-xy|\leq 6+1/64.
\]
It follows that $q/\beta^n=|\det D|/\beta^2<0.74$.

\emph{A path and one block $K$.}
For $J_1$ and $K$, there is one connection in each direction.
The remaining connection returns to $K$. Write $K'$ for $K$ with
this return term added. Let $e_1,e_2$ be the columns of $I_2$.
For some $i,j\in\{1,2\}$ and
$|\lambda|,|\mu|\leq 1$,
\[
 D=\begin{pmatrix}2&\lambda e_j^\top\\ \mu e_i&K'\end{pmatrix}.
\]
Expansion along the first row and then the first column gives
\[
 \det D=2\det K'-\lambda\mu\operatorname{cof}_{ij}(K').
\]
Since $|\det K|=20$, the cofactors of $K$ have magnitude at most
$6$, and the return term has magnitude at most $1/8$, \eqref{eq:change} gives
\begin{equation}\label{eq:Kprime}
 \begin{aligned}
 20-6/8&\leq|\det K'|\leq 20+6/8,\\
 |\operatorname{cof}_{ij}(K')|&\leq 6+1/8.
 \end{aligned}
\end{equation}
Consequently, $|\det D|\leq 381/8<0.69\beta^4$. Since $K$ comes
from a block $C_3$ of $S$, we have $n=3g+4$ and $q/\beta^n<0.69$.
For $J_2$ and $K$, \eqref{eq:product} and Table~\ref{tab:local}
give $q/\beta^n<0.78\cdot 0.94=0.7332$.

\subsection{Corrections at Zero Columns of \texorpdfstring{$R(\mathcal I)$}{R(I)}}
\label{app:repair}

\begin{lemma}\label{lem:repair}
Suppose that the remaining blocks consist of $C_m$ alone or $C_m$
and $K$, where $m\in\{5,7\}$. Put $r_5=2$, $r_7=1$, and
\[
 \mu_m=2\alpha_m+\alpha_m/8+\omega_0/64.
\]
If $R(\mathcal I)$ for the block $C_m$ has $r\geq r_m$ zero
columns, then
\begin{equation}\label{eq:repair}
 \frac{q}{\beta^n}
 \leq\frac{\sqrt{\gamma_m^{m-r_m}\mu_m^{r_m}}}
              {\beta^m\sqrt{\det W}}
 <\begin{cases}0.735,&m=5,\\0.691,&m=7.\end{cases}
\end{equation}
\end{lemma}

\begin{IEEEproof}
Let $p_j$ be column $j$ of $2(I_m+C_m)$. By
\eqref{eq:cycle-column} and \eqref{eq:cycle-range},
\begin{equation}\label{eq:linear-correction}
 -\alpha_m/3\leq 2p_j^\top W e_i
 =-\Delta_{j-i-1}\leq \alpha_m.
\end{equation}
Since $W$ is positive definite, $|w_{ik}|\leq\sqrt{w_{ii}w_{kk}}
=\omega_0$. If column $j$ of $R(\mathcal I)$ is zero,
the corresponding column of $M$ is $p_j$. For a correction $v$ to
this column we have
\begin{equation}\label{eq:corrected-column}
 \|p_j+v\|_W^2
 \leq 2\alpha_m+2p_j^\top Wv+\omega_0\|v\|_1^2,
\end{equation}
where $\|v\|_1=\sum_i|v_i|$.

If only $C_m$ remains, each such column receives a return term
$v=\delta e_i$ with $|\delta|\leq 1/8$. Its squared weighted norm
is therefore at most $\mu_m<\gamma_m$. Each other column contributes
at most $\gamma_m$. By \eqref{eq:weighted},
\[
 |\det D|^2\leq\frac{\gamma_m^{m-r}\mu_m^r}{\det W}
 \leq\frac{\gamma_m^{m-r_m}\mu_m^{r_m}}{\det W}.
\]
As $n=3g+m$, this proves the first inequality in \eqref{eq:repair}.

If $K$ also remains, denote the diagonal blocks after adding the
return terms by $K'$ and $M'$. At least one of the two outgoing
connections of $K$ goes to $C_m$, so at most one returns to $K$.
Thus $K'$ is invertible by \eqref{eq:Kprime}. Applying
\eqref{eq:schur} to
\[
 D=\begin{pmatrix}K'&Y\\ Z&M'\end{pmatrix}
\]
gives $\det D=\det K'\det(M'-Z(K')^{-1}Y)$. Each return to $K$
uses one row and one column. Thus $Y$ and $Z$ have the same
number $u\in\{1,2\}$ of nonzero entries. Among the $r$ columns
of $M$ corresponding to zero columns of $R(\mathcal I)$, $r-u$
receive return terms as before. Each of the other $u$ receives
a column $v$ of $-Z(K')^{-1}Y$.

For $u=1$, $v$ has at most one nonzero entry. By
\eqref{eq:Kprime} and \eqref{eq:linear-correction},
\[
 \|v\|_1\leq\frac{6+1/8}{20-6/8}<\frac13,\qquad
 2p_j^\top Wv\leq\frac{\alpha_m}{3}.
\]
For $u=2$, $K'=K$ and
\[
 -K^{-1}=\frac1{10}\begin{pmatrix}2&-3\\-3&2\end{pmatrix}.
\]
Each row and column of $Y$ and $Z$ contains at most one nonzero
entry. Hence $v=\lambda_1 e_i+\lambda_2 e_k$ with $i\ne k$, where
\[
 \lambda_1=\tfrac15(-1/8)^{h_1},\qquad
 \lambda_2=-\tfrac3{10}(-1/8)^{h_2}.
\]
Here $h_\ell$ counts the eliminated blocks on the two connections
whose product occurs in $\lambda_\ell$. Thus
$-1/40\leq\lambda_1\leq 1/5$ and
$-3/10\leq\lambda_2\leq 3/80$. Applying
\eqref{eq:linear-correction} separately to the two terms gives
\[
 2p_j^\top Wv\leq\alpha_m/5+\alpha_m/10<\alpha_m/3.
\]
In both cases $\|v\|_1\leq 1/2$. By \eqref{eq:corrected-column},
each of the $u$ columns now has squared weighted norm at most
\[
 \nu_m=2\alpha_m+\alpha_m/3+\omega_0/4.
\]
Applying \eqref{eq:weighted} to the Schur complement now gives
\[
 |\det D|^2\leq
 \frac{|\det K'|^2\gamma_m^{m-r}\mu_m^{r-u}\nu_m^u}{\det W}.
\]
By \eqref{eq:cycle-weight} and \eqref{eq:cycle-delta},
$1<\nu_m/\mu_m<23/20$.
Since $n=3g+m+3$ and $\beta^3=24$, the bound on $q/\beta^n$
for $C_m$ alone is multiplied by at most
\[
 \frac{|\det K'|}{24}\left(\frac{\nu_m}{\mu_m}\right)^{u/2}
 \leq\frac{83}{96}\cdot\frac{23}{20}
 =\frac{1909}{1920}<1.
\]
Finally, \eqref{eq:cycle-weight}--\eqref{eq:cycle-delta} give
$\mu_5<4.407$ and $\mu_7<4.329$. Substituting these bounds
and the corresponding values of $\gamma_m$ and $\det W$ in
\eqref{eq:repair} proves the numerical estimates.
\end{IEEEproof}

\subsection{A Cycle of Order Five With \texorpdfstring{$r=1$}{r = 1}}
\label{app:five}

\begin{lemma}\label{lem:five}
Let $S(\mathcal I)=C_5$ and $r=1$. Let $u$ and $v$ be the indices
of the zero row and zero column of $R(\mathcal I)$, respectively. Put
\[
 M=2(I_5+C_5)-R(\mathcal I),\quad
 N=\det M,\quad c=\operatorname{cof}_{uv}(M).
\]
For $|\delta|\leq 1/8$ we have
\begin{equation}\label{eq:five-pair}
 |N+\delta c|\leq 152-31\delta,\qquad
 N^2+c^2\leq 24065.
\end{equation}
\end{lemma}

\begin{IEEEproof}
We read row and column indices modulo five with representatives
$1,\ldots,5$. The \emph{step} of a $1$ in position $(i,j)$ of
$R(\mathcal I)$ is $j-i$ modulo five, represented in $\{1,2,3,4\}$.

\emph{At least one step is $1$ or $3$.}
By \eqref{eq:cycle-column}, the corresponding column of $M$ has
squared weighted norm $\eta_5+\Delta_0$ or $\eta_5+\Delta_2$.
Both values are less than $3.977$ by \eqref{eq:cycle-weight} and
\eqref{eq:cycle-delta}. The three other columns of $M$ corresponding
to nonzero columns of $R(\mathcal I)$ each contribute less than $5.633$.

Append $e_u$ to $M$ to form $X=[\,M\ \ e_u\,]$. Deleting the last
column gives determinant $N$. Deleting column $v$ gives $\pm c$
by expansion along the last column. The squared weighted norms
of $p_v$ and $e_u$ sum to $\eta_5<4.946$. By Cauchy--Binet and
\eqref{eq:weighted},
\[
 \begin{aligned}
 N^2+c^2&\leq\det(XX^\top)\\
 &\leq\frac{1}{0.16126}
 \left(\frac{3.977+3\cdot5.633+4.946}{5}\right)^5\\
 &<24065.
 \end{aligned}
\]
Replacing column $v$ of $M$ by $p_v+\delta e_u$ gives determinant
$N+\delta c$. By \eqref{eq:corrected-column}, this column contributes
at most $\mu_5<4.407$. Since $152-31\delta\geq152-31/8>140$,
\[
 \begin{aligned}
 |N+\delta c|^2
 &\leq\frac{3.977\cdot5.633^3\cdot4.407}{0.16126}\\
 &<140^2<(152-31\delta)^2.
 \end{aligned}
\]

\emph{All four steps belong to $\{2,4\}$.}
By a cyclic relabeling assume $u=1$. Read the steps in rows
$3,5,2,4$, in that order. A step $4$ in row $i$ followed by a
step $2$ in row $i+2$ would use column $i+4$ twice. Thus the
list consists of $\ell$ twos followed by $4-\ell$ fours.
For $\ell=1$ the entries yield the cycle $3\to5\to4\to3$.
For $\ell=3$ they yield $3\to5\to2\to4\to3$. Both contradict
$R(\mathcal I)^5=0$, since $5<n$.

The permutations $i\mapsto 2-i$ of the rows and $j\mapsto 3-j$
of the columns are both even. They preserve $2(I_5+C_5)$,
interchange steps $2$ and $4$, and move the correction to the
intersection of the new zero row and zero column of $R(\mathcal I)$.
Thus the polynomial $N+\delta c$ is unchanged.
This reduces $\ell=4$ to $\ell=0$. In the latter case
$R(\mathcal I)=J_5^\top$, so Lemma~\ref{lem:cof} gives
$(N,c)=(152,-31)$. Both bounds in \eqref{eq:five-pair} are attained.

For $\ell=2$, we have $v=4$ and
\[
 M=\begin{pmatrix}
 2&2&0&0&0\\
 -1&2&2&0&0\\
 0&0&2&2&-1\\
 0&0&-1&2&2\\
 2&-1&0&0&2
 \end{pmatrix}.
\]
Expanding $M(1\mid4)$ along its second and third rows gives
\[
 c=-\begin{vmatrix}2&-1\\-1&2\end{vmatrix}
     \begin{vmatrix}-1&2\\2&-1\end{vmatrix}=9.
\]
Let $d_j=\operatorname{cof}_{1j}(M)$ and $d=(d_1,\ldots,d_5)^\top$.
The two permutations above fix $M$ and row $1$, giving $d_1=d_2$
and $d_3=d_5$. As $Md=Ne_1$ and $d_4=c$, rows $3$, $2$ and $1$
give $d_3=-2c$, $d_1=-2d_3$ and $N=4d_1=144$, respectively.
Thus $0<144+9\delta<152-31\delta$ and $144^2+9^2<24065$.
\end{IEEEproof}

\begin{corollary}\label{cor:five}
Suppose block $i_0$ is $C_5$ with $r=1$. If it is the only
remaining block, then $q\leq Q_n$. Otherwise, \eqref{eq:onefive}
holds.
\end{corollary}

\begin{IEEEproof}
If only this block remains, then $n=3g+5\geq 8$ and
$\delta=-(-1/8)^g$ satisfies $|\delta|\leq 1/8$. By
\eqref{eq:five-pair} and Lemma~\ref{lem:construction},
\[
 q=24^g|N+\delta c|\leq 24^g(152-31\delta)=Q_n.
\]

Otherwise, let $\lambda$ be the unique outgoing entry, in column
$j$. Delete the five rows of this block from $D$ to obtain $Y$.
All internal columns except $v$ vanish in $Y$. Hence each nonzero
term in the Laplace expansion along these rows uses the four
internal columns other than $v$, together with either $v$ or $j$.
The two minors are $N$ and $\pm\lambda c$. Their complementary
minors $z_1,z_2$ use distinct column sets of $Y$. Since
$|\lambda|\leq1$, Cauchy--Schwarz and Cauchy--Binet give
\[
 \begin{aligned}
 |\det D|^2&=|Nz_1\pm\lambda cz_2|^2\\
 &\leq(N^2+c^2)(z_1^2+z_2^2)\\
 &\leq24065\det(YY^\top).
 \end{aligned}
\]
Now $\det(YY^\top)\leq\prod_{i\ne i_0}V_i^2$ by \eqref{eq:fischer}.
Taking square roots, dividing by $\beta^{\sum_i m_i}$, and using
$m_{i_0}=5$ and $\sqrt{24065}<0.78\beta^5$ proves
\eqref{eq:onefive}.
\end{IEEEproof}

\end{document}